\documentclass[onecolumn,11pt]{elsarticle}

\usepackage{amsmath,amssymb}
\usepackage{booktabs}
\usepackage{graphicx}
\usepackage[hidelinks]{hyperref}
\usepackage{microtype}
\usepackage{subcaption}

\journal{The Journal of Horticultural Science and Biotechnology}

\newcommand{\PPFD}{\mathrm{PPFD}}

\newcommand{\DLI}{\mathrm{DLI}}
\newcommand{\umol}{\mu\mathrm{mol}}

\usepackage{placeins}

\begin{document}

\begin{frontmatter}

\title{Dynamic Modeling of Lettuce Growth Responses to Time-Varying Light Inputs: A Nonlinear State-Space Approach}

\author[First]{Sajad Ahmadi}
\author[Second]{Eric J. Stallknecht}
\author[First]{Javad Mohammadpour Velni}

\address[First]{Dept. of Mechanical Engineering, Clemson University, Clemson, SC 29634, USA (Email: \{sahmadi, javadm\}@clemson.edu).}
\address[Second]{School of Plant and Environmental Sciences, Virginia Tech, 1444 Diamond Springs Road, Virginia Beach, VA 23455, USA (Email: ericjs3@vt.edu).}

\begin{abstract}
Daily images can reveal how greenhouse crops respond to changing light conditions before harvest. This paper reports the results of combining camera measurements and light records to estimate projected canopy area and harvest biomass of Hydrolique and Rabello lettuce. Separate cultivar models use records of photosynthetic photon flux density (PPFD) from sunlight and supplemental light, sampled every five minutes, together with an index of recent light exposure. These inputs are used to estimate daily changes in mean projected canopy area per plant, with final projected canopy area subsequently related to harvest mass. Model performance is evaluated by withholding complete growth records and estimating them with models fitted to the remaining data. Representing the dynamic light environment using the full PPFD time series reduced root mean squared error (RMSE) by approximately 17\% compared with representing light using only daily light integral (DLI). Incorporating processed daily camera measurements to update model estimates further reduced RMSE by approximately 83\%, resulting in an RMSE of 1.34 cm$^2$ per plant across cultivars. These daily errors quantify agreement between estimated projected canopy area from the model and the corresponding projected canopy area values derived from camera images. The workflow provides a reproducible link among plant images, intraday light profiles, growth dynamics, and harvest outcomes.
\end{abstract}


\end{frontmatter}

\section{Introduction}
\label{sec:introduction}
Controlled environment agriculture (CEA) and greenhouse production can benefit from measurements of crop growth throughout cultivation \cite{Zhang2025OpticalSensing, Yu2025GreenhouseSensing}. For leafy greens such as lettuce, the harvested product is the vegetative canopy, making leaf expansion and its relationship to fresh and dry mass useful indicators of crop development \cite{Palsha2024,Jeong2024}. Supplemental lighting can increase growth, but the response depends on plant age, canopy size, cultivar, and the natural sunlight already available in the greenhouse \cite{Morrow2008,Massa2008,Singh2015,Faust2018,Neo2022}. Measurements of final biomass show the outcome of a lighting treatment. Repeated measurements during cultivation are also needed to establish when treatments begin to differ, whether responses are immediate or delayed, and how changing light conditions relate to visible leaf expansion.

Image-based phenotyping, that is the measurement of plant traits from images, offers a way to monitor crop development without destructive sampling. Repeated camera images can be used to estimate projected canopy area and track canopy development, providing information that may support lighting decisions \cite{Gehan2017,Li2020}. Lettuce canopy expansion can be monitored with fixed greenhouse cameras, although variable illumination and background objects make these images more difficult to analyze than those acquired under controlled laboratory conditions \cite{CardenasGallegos2025}. Interpreting the resulting growth records requires information about both light intensity and daily light exposure. Photosynthetic photon flux density (PPFD) describes the rate of photosynthetically active photons received per unit area at canopy level, whereas daily light integral (DLI) describes the total PPFD received over a day. DLI summarizes daily light exposure but does not indicate when the light was received, whether supplemental light from light-emitting diodes (LEDs) overlapped with bright sunlight, or how long plants experienced low or rapidly changing light. These differences matter because lettuce photosynthesis responds less strongly to additional light at high PPFD, and similar DLI values can produce different responses when light intensity varies substantially within a day \cite{Marcelis2006,Faust2018,Yan2019,Bhuiyan2021,Liu2021}. Two lighting schedules can therefore provide similar daily light totals while delivering supplemental light at different times. A growth model should retain these intraday light measurements when estimating the next day's projected canopy area.

Lighting control studies have proposed several strategies for supplemental lighting, including LED control based on thresholds, methods that supply the remaining light needed to reach a DLI target, and approaches that use sunlight forecasts and optimization \cite{vanIersel2017,Weaver2019,Mosharafian2021,Afzali2021}. Dynamic lettuce models similarly describe growth over time in response to incident photosynthetically active radiation (PAR) and greenhouse conditions \cite{vanHenten1994,Padmanabha2020}. Experiments under changing illumination show that lettuce responses include short delays in photosynthetic adjustment as well as longer responses to recent light exposure, with differences among cultivars \cite{Bhuiyan2021,Makinen2025,Kong2026}. These findings motivate the practical objective of estimating daily changes in projected canopy area from the current canopy area, recent light exposure, and the expected sunlight and supplemental lighting over the next day. The nonlinear state-space model addresses this objective by updating two quantities each day, mean projected canopy area per plant and a model index that summarizes recent light exposure. This index represents light history rather than a directly measured physiological trait. The model uses the sequence of PPFD measurements throughout the day to estimate changes in projected canopy area and relates final projected canopy area to dry and fresh mass at harvest.

This study combines daily images from 12 fixed cameras with light records from two successive greenhouse crop cycles, referred to as temporal replicates. Six lighting schedules produced different light exposures. Always On supplied the maximum supplemental LED output throughout the photoperiod, whereas Always Off supplied no supplemental light. Prediction used sunlight forecasts and electricity prices to schedule lighting toward a daily light target. Heuristic adjusted supplemental light based on the remaining daily light requirement and the time left in the photoperiod, without using a sunlight forecast. Peak 4:30 and Peak 11 used an optimal control formulation that penalized the highest scheduled LED output, beginning at 4:30~AM and 11:00~AM, respectively. Their implementation settings are summarized in Section~\ref{sec:optimization}. Together, these schedules varied the amount and timing of supplemental light, its overlap with sunlight, and fluctuations within a day. An LED command refers to the requested supplemental light output at a given control step of five minutes. Images were collected for Hydrolique, Rabello, and Sungari, but growth modeling used only Hydrolique and Rabello because Sungari's darker canopy could not be reliably separated from the background.

The objective of this study is to develop and evaluate a nonlinear state-space model that uses intraday PPFD measurements and daily projected canopy area derived from cameras to estimate lettuce growth and relate final projected canopy area to harvest biomass. The study evaluates whether retaining PPFD measurements sampled every five minutes provides information beyond daily light integral (DLI) and whether daily image updates improve reconstruction of the observed growth trajectories.

The rest of the paper is organized as follows. Section~\ref{sec:materials_methods} describes the greenhouse system, lighting schedules, data processing, and dynamic model. Section~\ref{sec:results} presents and interprets the light inputs, plant outcomes, and model evaluation, including the principal study limitations. Section~\ref{sec:conclusions} summarizes the main conclusions, prospective control implications, and remaining validation needs.

\section*{Nomenclature}
\phantomsection
\label{sec:key_notation}
{\small
\setlength{\tabcolsep}{4pt}
\begin{center}
\begin{tabular}{@{}p{0.17\textwidth}p{0.60\textwidth}p{0.17\textwidth}@{}}
\toprule
Symbol & Definition & Units \\
\midrule
$\PPFD$, $\DLI$ & Photosynthetic photon flux density and its daily integral & $\umol$ m$^{-2}$ s$^{-1}$; mol m$^{-2}$ d$^{-1}$ \\
$v,g,k,j$ & Cultivar, trajectory, daily transition, and five minute bin indices & Indices \\
$\mathbf{x}_{v,g,k}$ & Crop state $[L_{v,g,k},q_{v,g,k}]^\top$ & Mixed \\
$L_{v,g,k}$ & Mean projected canopy area per plant & cm$^2$ per plant \\
$q_{v,g,k}$ & Bounded recent light state & Dimensionless \\
$\mathbf{p}_{g,k}$ & Complete daily PPFD input vector & $\umol$ m$^{-2}$ s$^{-1}$ \\
$P_{g,k,j}$ & Incident sunlight plus LED PPFD & $\umol$ m$^{-2}$ s$^{-1}$ \\
$P_{s,v}$ & Cultivar specific PPFD response scale & $\umol$ m$^{-2}$ s$^{-1}$ \\
$s_{v,g,k,j}$, $\chi_{v,g,k,j}$ & Saturating target and induction adjusted response & Dimensionless \\
$R_{v,g,k}$ & Integrated intraday response & Dimensionless \\
$G_{v,g,k}$ & Apparent projected canopy area gain & cm$^2$ per plant d$^{-1}$ \\
$L^-_{v,g,k}$, $L^+_{v,g,k}$ & Projected canopy area before and after target correction & cm$^2$ per plant \\
$y^L_{v,g,k}$ & Processed daily projected canopy area target derived from images & cm$^2$ per plant \\
$\ell_{v,g,k}$ & Asymmetric target correction gain & Dimensionless \\
$\hat M^{\mathrm{dry}}$, $\hat M^{\mathrm{fresh}}$ & Terminal dry and fresh mass outputs & grams per plant \\
$\tau_i$, $\tau_q$ & Intraday induction and recent light time constants & min; d \\
\bottomrule
\end{tabular}
\end{center}
}

\section{Materials and Methods}
\label{sec:materials_methods}
\subsection{Experimental site and crop}
\label{sec:greenhouse_system}

\begin{figure}
\centering
\includegraphics[width=\textwidth]{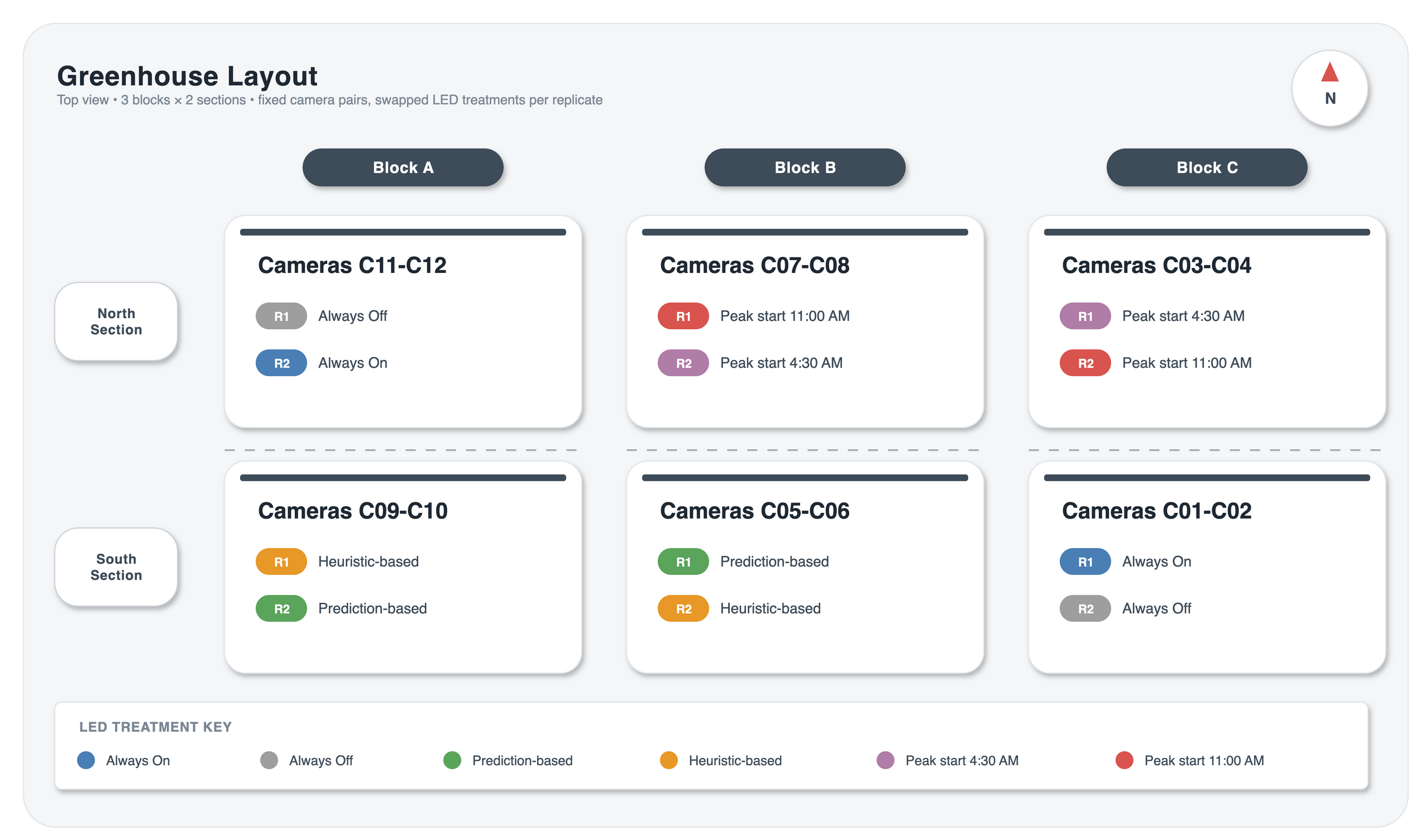}
\caption{Greenhouse layout and camera pair treatment assignments. LED schedules were reassigned among camera pairs between Replicate 1 and Replicate 2 to reduce confounding between treatment and bench position.}
\label{fig:greenhouse_context}
\end{figure}

The experiment was conducted at the Virginia Tech Hampton Roads Agricultural Research and Extension Center in Virginia Beach, Virginia, USA. Six bench zones under the same greenhouse environment received different LED schedules, and each zone was monitored by a pair of fixed overhead cameras (Figure~\ref{fig:greenhouse_context}). The experiment included two replicates: Replicate 1 ran from 20 February to 19 March 2026, and Replicate 2 ran from 20 March to 15 April 2026. LED schedules were reassigned among camera pairs between replicates to reduce confounding between treatment and bench position.

\begin{figure}
    \centering
    \begin{subfigure}[t]{0.48\columnwidth}
        \includegraphics[width=\linewidth]{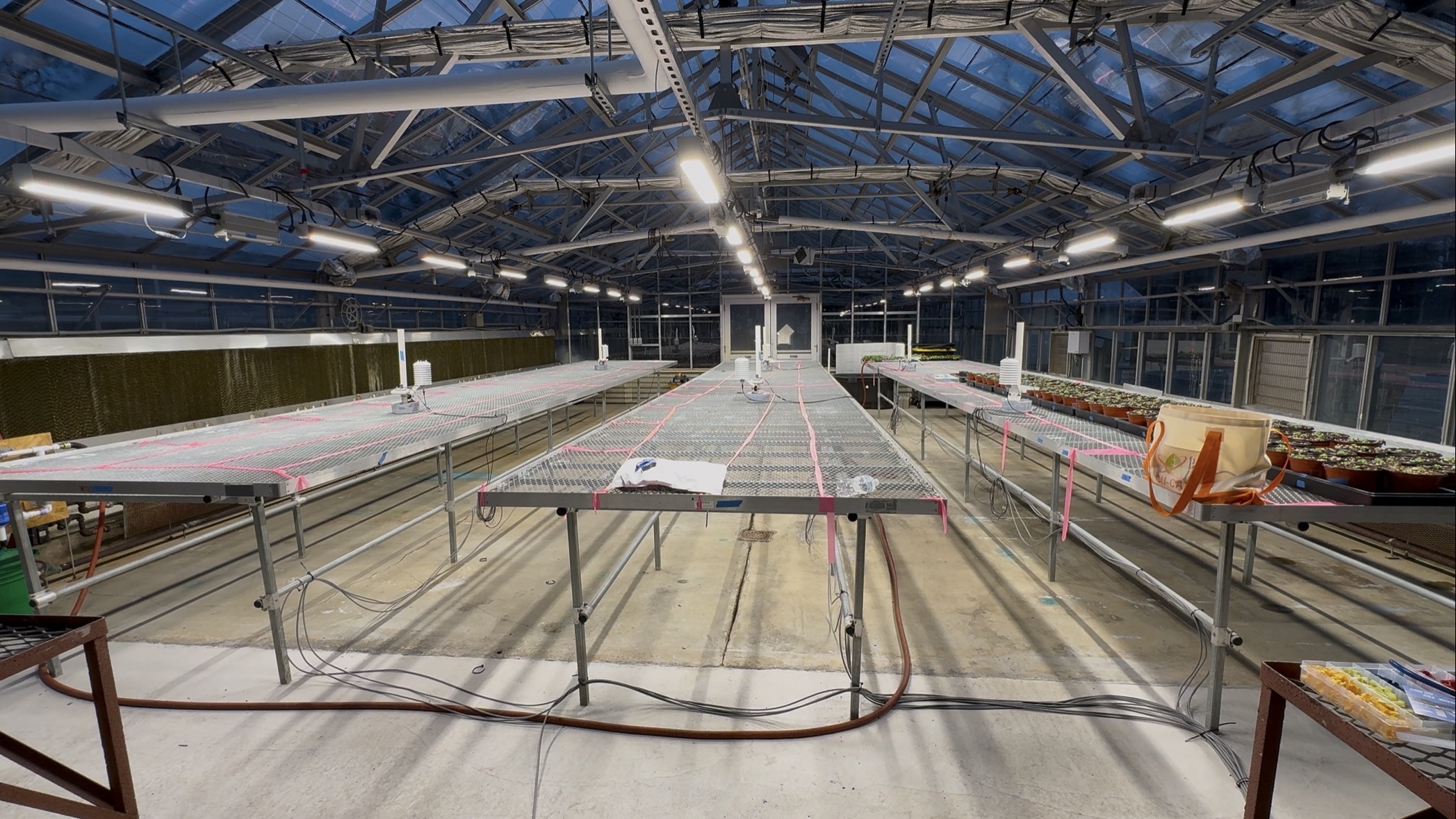}
        \caption{Interior view showing the benching tables and overhead LED mounting infrastructure from the south side.}
        \label{fig:greenhouse_interior.jpg}
    \end{subfigure}
    \hfill
    \begin{subfigure}[t]{0.48\columnwidth}
        \includegraphics[width=\linewidth]{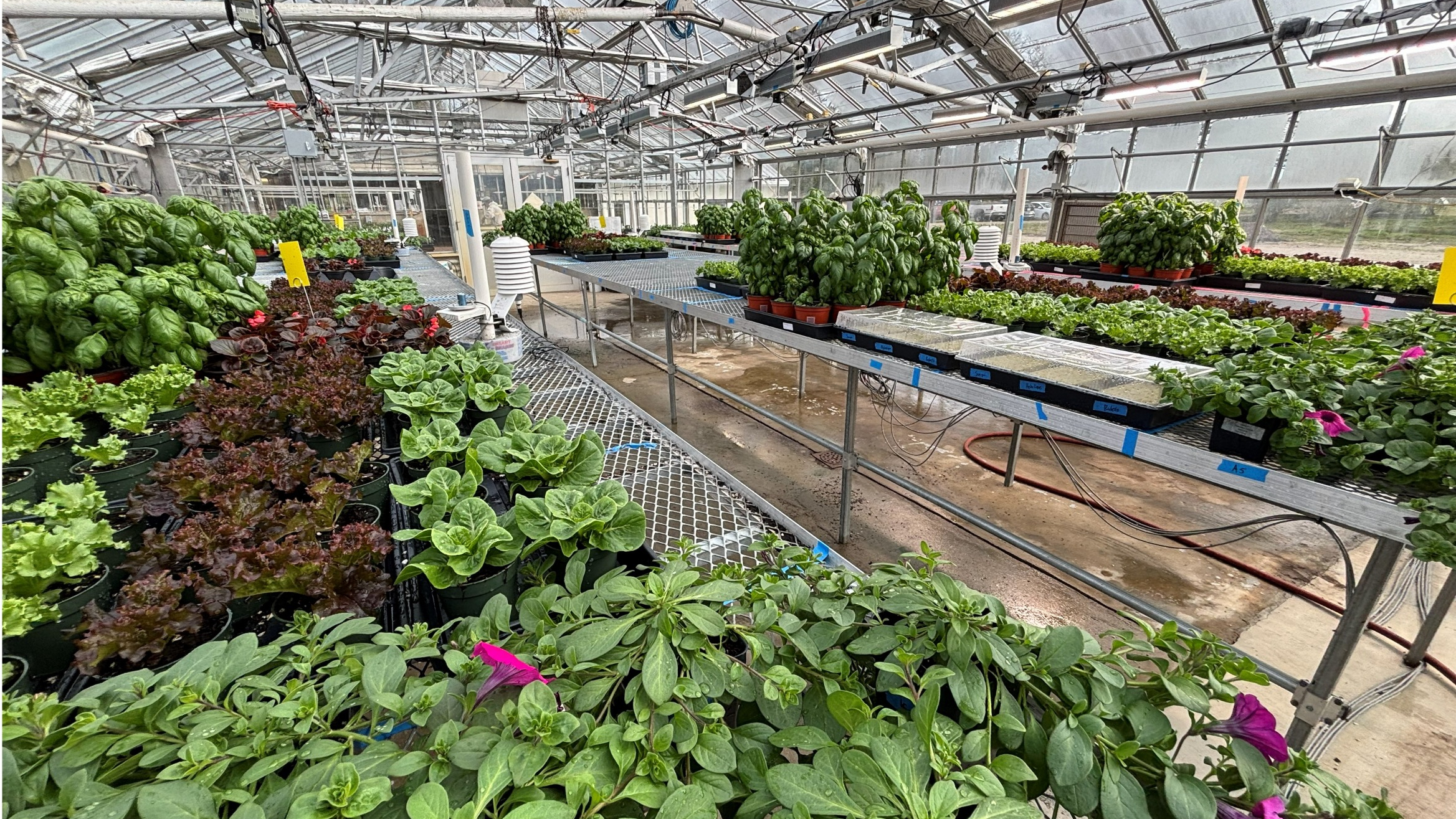}
        \caption{Greenhouse one day before harvest, with the lettuce canopy at terminal size.}
        \label{fig:greenhouse_preharvest}
    \end{subfigure}
    \caption{Interior views of the greenhouse showing the fixed benches and LED layout. Cameras remained fixed above the benches during each replicate, allowing pots to appear in consistent image locations across days and enabling repeated rim detections to be grouped into stable pot centers.}
    \label{fig:greenhouse_views}
\end{figure}

The planted crop comprised Hydrolique, Rabello, and Sungari lettuce (\textit{Lactuca sativa} L.). Each camera viewed three baskets of six pots each, and the image analysis used six Hydrolique and six Rabello pots per camera, giving 12 target pots per cultivar for each treatment at each replicate. Sungari was retained in harvest measurements but excluded from the trajectories derived from images because its darker canopy produced unreliable masks. The complete harvest table contained 864 plant records. Figure~\ref{fig:greenhouse_views} shows representative interior views of the greenhouse.

\subsection{Light sensing, lighting control, and imaging}
\label{sec:system_architecture}

\begin{figure}
\centering
\includegraphics[width=0.9\textwidth]{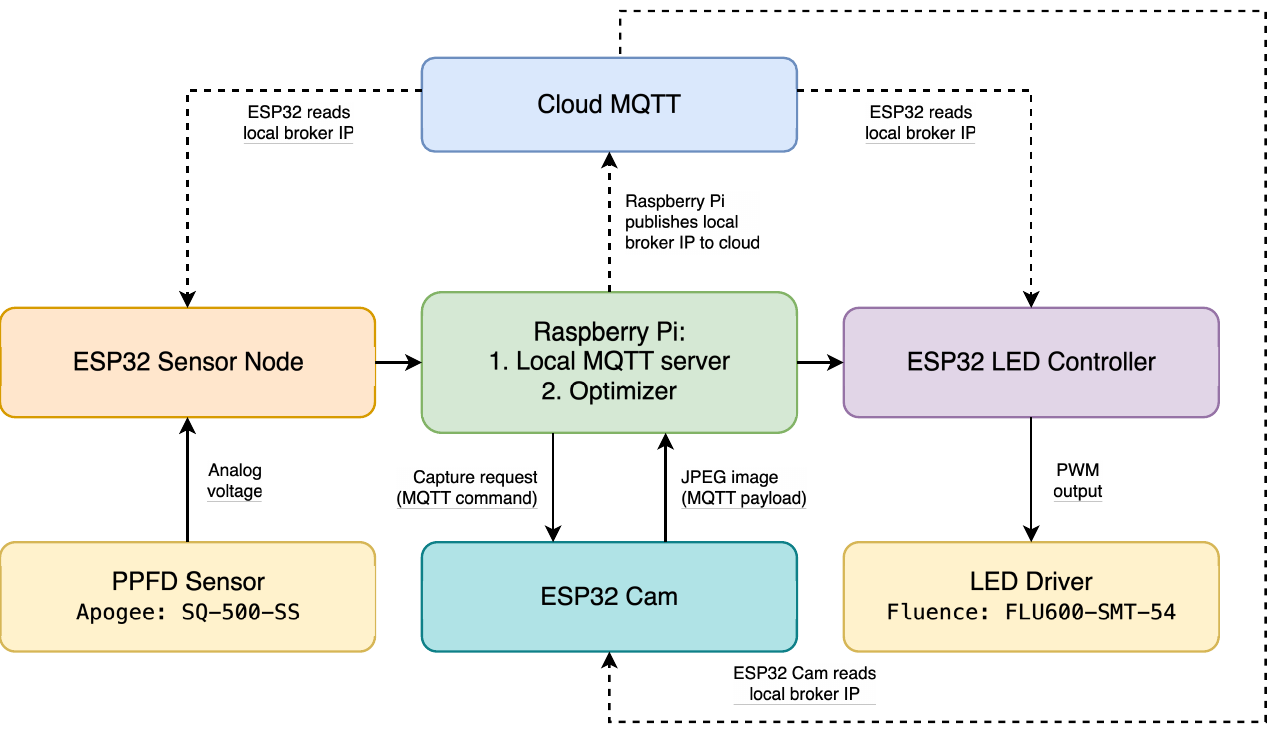}
\caption{Sensing and control architecture of the greenhouse platform. A Raspberry Pi hosts the local MQTT broker and the lighting optimizer, while ESP32 nodes publish quantum sensor readings, apply LED commands as PWM duty cycles, and return camera frames on request. Solid arrows show the local measurement, command, and image paths. Dashed arrows show the startup step in which nodes obtain the local broker address from a cloud MQTT topic; no measurement, image, or control data pass through the cloud.}
\label{fig:system_architecture}
\end{figure}

Light measurement, LED actuation, and image acquisition used the platform described in \cite{ahmadi2026comparative} and summarized in Figure~\ref{fig:system_architecture}. A Raspberry Pi ran the sunlight forecast and lighting optimization of Section~\ref{sec:optimization} and exchanged data with ESP32 microcontroller nodes through a local Message Queuing Telemetry Transport (MQTT) broker \cite{MQTT2019}. Incident sunlight PPFD was the mean of four Apogee SQ-500-SS quantum sensors \cite{ApogeeSQ500} placed along the greenhouse, and each bench zone was lit by Fluence FLU600-SMT-54 LED fixtures \cite{FluenceFLU600} driven by pulse width modulation (PWM). Sensor voltage and PWM duty were converted to PPFD as
\begin{equation}
\label{eq:ppfd_calibration}
\begin{aligned}
\PPFD_{\mathrm{sens}}(t)&=k_sV_{\mathrm{sens}}(t),\\
\PPFD_{\mathrm{LED}}(t)&=\gamma u_{\mathrm{PWM}}(t),
\end{aligned}
\end{equation}
where $k_s=100$ $\umol$ m$^{-2}$ s$^{-1}$ mV$^{-1}$, $u_{\mathrm{PWM}}\in[0,1]$, and $\gamma=261$ $\umol$ m$^{-2}$ s$^{-1}$. Sensing and LED commands were updated every five minutes. Twelve ESP32-CAM modules captured overhead images on request, and each image was stored with its camera identifier and timestamp for the pipeline in Section~\ref{sec:image_processing}. Because sensing, optimization, and actuation ran on the greenhouse local network, scheduling continued during interruptions of the internet connection.

\subsection{Lighting treatments}
\label{sec:lighting_schedules}
\label{sec:optimization}

The six schedules introduced in Section~\ref{sec:introduction} are documented in \cite{ahmadi2026comparative}, so only the settings needed to interpret the resulting light inputs are given here. All treatments used the 04:30--20:30 photoperiod except Peak 11, whose 16~h photoperiod was shifted to 11:00--03:00. All treatments shared a target DLI of $D_{\mathrm{tar}}=17$ mol m$^{-2}$ d$^{-1}$, and an LED output limit of $\bar u=261$ $\umol$ m$^{-2}$ s$^{-1}$. Always On held the LEDs at $\bar u$ throughout the photoperiod, and Always Off received sunlight only. Heuristic used no sunlight forecast and, at each step $t$ of five minutes, applied the uniform supplemental PPFD needed to supply the remaining DLI over the remaining photoperiod,
\begin{equation}
\label{eq:heuristic_command}
x_t=\min\!\left(\bar u,\max\!\left[0,
\frac{10^6(D_{\mathrm{tar}}-D_0^t)}{\Delta t\,N_t}\right]\right),
\end{equation}
where $D_0^t$ is the DLI accumulated by step $t$, $N_t>0$ is the number of remaining steps, and $\Delta t=300$ s.

Prediction, Peak 4:30, and Peak 11 instead solved a linear program over the rest of the day at every step of five minutes. Sunlight was predicted with a first order Markov chain trained on National Solar Radiation Database records for the site \cite{NSRDB2018}, with outdoor irradiance converted to indoor PPFD using a greenhouse transmission factor of 0.662 estimated from simultaneous indoor and outdoor measurements. The program minimized a weighted sum of LED commands plus a penalty $\lambda$ on the peak command, subject to the LED limit, a usable PPFD ceiling of 500 $\umol$ m$^{-2}$ s$^{-1}$ for sunlight plus LED, and the remaining DLI requirement. Prediction weighted each step by a tariff that varied by time of use, with \$0.10, \$0.14, and \$0.20 kWh$^{-1}$ for off-peak, mid-peak, and peak periods with $\lambda=0$. Peak 4:30 used uniform weights and Peak 11 used zero weights, both with $\lambda=0.2$, with the peak penalty applied from 04:30 and 11:00, respectively. The crop model used the resulting incident PPFD records rather than the controller decision variables.

\subsection{Light input data processing} \label{sec:light_input_processing}

Each treatment day was aligned to 4:30~AM and represented by $M=288$ bins of five minutes each over 24 hours. The 28 days in Replicate 1 and 27 days in Replicate 2, each with six lighting treatments, yielded 330 daily treatment records and 95,040 PPFD samples (288 samples per record). Prediction, Heuristic, Peak 4:30, and Peak 11 (see Section \ref{sec:optimization}) used their recorded LED output settings. Always Off used measured sunlight, while Always On added 261 $\umol$ m$^{-2}$ s$^{-1}$ from 04:30 to 20:30. The controller's 500 $\umol$ m$^{-2}$ s$^{-1}$ scheduling limit was not used to clip biological input; the model retained incident PPFD and applied the smooth response in Section~\ref{sec:dynamic_model}.

\subsection{Image processing} \label{sec:image_processing}

For each camera and replicate, recurring pot rim detections were clustered across dates into 18 persistent centers within three black basket regions of six pots each. The repeated geometry stabilized pot identity when individual rims or seedlings were temporarily obscured. Visually checked rims supplied a reference diameter of four inches for converting pixel area to cm$^2$, while the basket and pot support regions rejected background foliage. The quantitative map assigned six Hydrolique and six Rabello identities per camera. Hydrolique was identified from the strongest validated green basket evidence and Rabello from the remaining validated green cultivar basket specified by the camera map. 

\begin{figure}
\centering
\includegraphics[width=\textwidth]{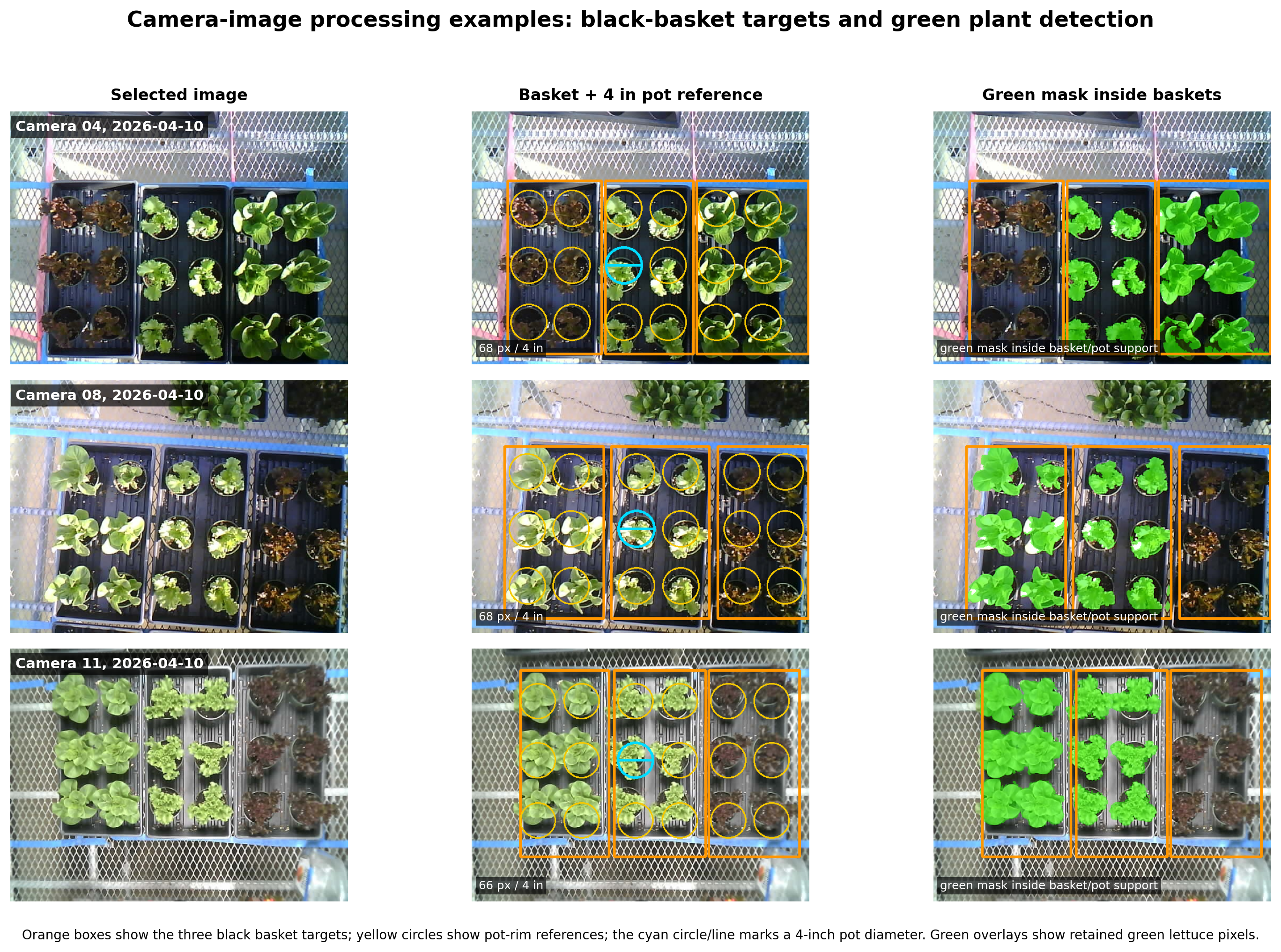}
\caption{Representative image processing steps for three cameras on the same day. Left: selected daily frame. Center: the three basket targets of six pots each (orange), checked pot rim centers (yellow), and the rim used as the scale reference of 4 inches (cyan). Right: retained plant pixels restricted to the basket support. Sungari is visible but excluded from modeling.}
\label{fig:camera_examples}
\end{figure}

Foliage masks combined hue, saturation, and value (HSV) information with Excess Green and auxiliary red or brown evidence. Blue and cyan greenhouse structures, walls, and tray regions were rejected before the refined plant mask was restricted to the learned basket support. Retained pixels were assigned to the nearest persistent pot center. Figure~\ref{fig:camera_examples} shows the selected source frames, pot scale overlays, and resulting masks. 

The image dataset comprised 288 pot growth records across the two crop cycles: 12 cameras, two replicates, two cultivars, and six target pots per cultivar and camera. For modeling, daily pot estimates were averaged within each cultivar, lighting treatment, and replicate, with 12 target pots contributing to each group. Thus, each cultivar had 12 group growth records, and the modeled quantity was the mean projected canopy area per plant, expressed in cm$^2$ per plant. Projected canopy area was estimated from the visible plant pixels retained by the image segmentation pipeline and scaled using the pot rim reference of four inches. This measurement represents the visible canopy area projected onto the camera image plane, rather than the total surface area of all leaves or the average area of an individual leaf. The reported group mean was obtained by averaging the projected canopy area estimates of the 12 target plants within each cultivar, lighting treatment, and replicate. After the crop cycle, each complete group mean trajectory was constrained to be nondecreasing over days, so that isolated drops caused by segmentation errors, occlusion, or changes in leaf angle did not appear as canopy loss.

No destructive harvest measurement entered this construction. The conversion from pixels to area used only the visually checked pot rim reference of four inches. Dry and fresh mass therefore remain external to the daily trajectories and enter the analysis only as the terminal outputs of Section~\ref{sec:dynamic_model} and as references for evaluating harvest mass estimates in Section~\ref{sec:results}. The daily projected canopy area observation used by the observer mode in Section~\ref{sec:dynamic_model} is a trajectory derived solely from camera measurements.

\subsection{Modeling growth response to light} \label{sec:dynamic_model}

For each cultivar, the model converts one day of incident PPFD into an effective light response, uses that response to update a recent light state, and then predicts the next day's projected canopy area. Dry and fresh mass are modeled only at harvest. Here, $v$ indexes cultivar (Hydrolique or Rabello), $g$ indexes the trajectory of one treatment in one replicate, $k$ indexes the daily transition from day $k$ to day $k+1$, and $j$ indexes the PPFD intervals of five minutes within that transition. The two cultivars share the same model structure but have independently fitted parameters.

Each daily input begins at 4:30~AM and contains $M=288$ PPFD samples:
\begin{equation}
\label{eq:daily_ppfd_vector}
\mathbf{p}_{g,k}=
\begin{bmatrix}
P_{g,k,0}&P_{g,k,1}&\cdots&P_{g,k,M-1}
\end{bmatrix}^{\top},
\qquad M=288.
\end{equation}
The incident PPFD in bin $j$ is
\begin{equation}
\label{eq:incident_ppfd}
P_{g,k,j}=P^{\mathrm{sun}}_{g,k,j}+P^{\mathrm{LED}}_{g,k,j},
\end{equation}
where $P^{\mathrm{sun}}_{g,k,j}$ and $P^{\mathrm{LED}}_{g,k,j}$ are the sunlight and treatment LED PPFDs, respectively. The incident sum is not hard clipped at the controller's 500 $\umol$ m$^{-2}$ s$^{-1}$ absorbable light limit. Instead, it is captured by the following smooth, cultivar specific response
\begin{equation}
\label{eq:saturating_response}
s_{v,g,k,j}=1-\exp\!\left(-\frac{P_{g,k,j}}{P_{s,v}}\right),
\end{equation}
where $P_{s,v}>0$ is the fitted PPFD response scale for cultivar $v$. The dimensionless response $s_{v,g,k,j}$ is most sensitive at low PPFD and has a declining marginal response as PPFD increases. It therefore assigns less marginal effect to an LED command superimposed on bright sunlight than to the same command delivered during a low light interval.

To retain the order of the 288 samples, an auxiliary first order induction filter is reset to $a^{\mathrm{ind}}_{v,g,k,0}=0$ at the beginning of each daily vector and propagated as
\begin{equation}
\label{eq:induction_state}
a^{\mathrm{ind}}_{v,g,k,j+1}=a^{\mathrm{ind}}_{v,g,k,j}
+\lambda_i\left(s_{v,g,k,j}-a^{\mathrm{ind}}_{v,g,k,j}\right),
\qquad
\lambda_i=1-\exp\!\left(-\frac{\Delta t_p}{\tau_i}\right).
\end{equation}
Here $\Delta t_p=5$ min is the PPFD sampling interval and $\tau_i=5$ min is the fixed induction time constant. The induction adjusted response in bin $j$ is
\begin{equation}
\label{eq:realized_response}
\chi_{v,g,k,j}=\min\!\left(s_{v,g,k,j},a^{\mathrm{ind}}_{v,g,k,j+1}\right).
\end{equation}
The minimum imposes a penalty after an upward light transition, but does not allow residual induction to increase the response after PPFD decreases. The resulting daily effective response is
\begin{equation}
\label{eq:daily_effective_response}
R_{v,g,k}=\frac{\Delta t_p}{T_{\mathrm{ref}}}
\sum_{j=0}^{M-1}\chi_{v,g,k,j},
\qquad T_{\mathrm{ref}}=16~\mathrm{h},
\end{equation}
where $\Delta t_p$ is expressed in hours in Eq.~\eqref{eq:daily_effective_response}. Thus, $R_{v,g,k}$ is a nonnegative, dimensionless summary that retains the saturation and transition effects of every PPFD sample. Consequently, schedules with similar DLI can have different $R_{v,g,k}$ values if their high light overlap or within day transition sequences differ.

After $R_{v,g,k}$ is computed, the daily crop state is
\begin{equation}
\label{eq:state_definition}
\mathbf{x}_{v,g,k}=
\begin{bmatrix}
L_{v,g,k}\\
q_{v,g,k}
\end{bmatrix},
\end{equation}
where $L_{v,g,k}$ is mean projected canopy area in cm$^2$ per plant and $q_{v,g,k}\in[0,1]$ is a dimensionless recent light state. The first three days are assigned the zero emergence baseline. The recent light state is updated from the first daily PPFD vector.

For the bounded updates below, define
\begin{equation}
\label{eq:clip_operator}
\operatorname{clip}[z,a,b]=\min\!\left(b,\max(a,z)\right).
\end{equation}
The recent light state carries the effective response across days according to
\begin{equation}
\label{eq:recent_light_state}
q_{v,g,k+1}=\operatorname{clip}\!\left[
q_{v,g,k}+\lambda_q\left(R_{v,g,k}-q_{v,g,k}\right),0,1
\right],
\qquad
\lambda_q=1-\exp\!\left(-\frac{1}{\tau_q}\right),
\end{equation}
where the recent light time constant is fixed at $\tau_q=3$ d for both cultivars. The projected canopy area transition uses the midpoint state
\begin{equation}
\label{eq:recent_light_midpoint}
\bar q_{v,g,k}=\frac{q_{v,g,k}+q_{v,g,k+1}}{2}
\end{equation}
and the corresponding multiplier
\begin{equation}
\label{eq:recent_light_multiplier}
f_q(\bar q_{v,g,k})=\operatorname{clip}\!\left[
\exp\!\left(\theta_{q,v}(\bar q_{v,g,k}-q_{\mathrm{ref}})\right),0.50,2.00
\right],
\qquad q_{\mathrm{ref}}=0.5,
\end{equation}
where $\theta_{q,v}$ is fitted independently for each cultivar. The variable $q_{v,g,k}$ summarizes recent effective light exposure and is not intended to represent a directly measured biochemical quantity or biomass pool. It allows the model to predict different projected canopy area increments for the same current value of $R_{v,g,k}$ when the preceding light histories differ.

The remaining terms in the projected canopy area transition describe replicate, age, and canopy size effects. In the propagation equations, $L^+_{v,g,k}$ denotes the current projected canopy area after any target correction. The replicate for trajectory $g$ is $r_g\in\{1,2\}$, and $\mathbb{I}(r_g=2)$ indicates Replicate 2. Also, $z_{a,k}$ is the standardized $\log(1+k)$ plant age, and $A_p=\pi(5.08)^2=81.07$ cm$^2$ is the area of a pot with a diameter of 4 inches. The apparent projected canopy area gain is
\begin{equation}
\label{eq:apparent_gain}
\begin{aligned}
G_{v,g,k}=\exp\!\bigg(&\log G_{v,0}
+\theta_{G,v,r}\mathbb{I}(r_g=2)
+\theta_{G,v,a}z_{a,k}\\
&+\theta_{G,v,L}\log\!\left(1+\frac{L^+_{v,g,k}}{A_p}\right)\bigg),
\end{aligned}
\end{equation}
where $G_{v,0}>0$ is the cultivar specific baseline projected canopy area gain in cm$^2$ per plant d$^{-1}$ and $\theta_{G,v,r}$, $\theta_{G,v,a}$, and $\theta_{G,v,L}$ are fitted coefficients. The canopy size multiplier is
\begin{equation}
\label{eq:canopy_multiplier}
f_L(L)=\min\!\left(2.25,0.20+\sqrt{\frac{L}{A_p}}\right).
\end{equation}
With $L^-_{v,g,k+1}$ denoting the next PPFD driven forecast before correction, the daily projected canopy area transition is
\begin{equation}
\label{eq:leaf_transition}
L^-_{v,g,k+1}=L^+_{v,g,k}
+G_{v,g,k}R_{v,g,k}f_L(L^+_{v,g,k})f_q(\bar q_{v,g,k}).
\end{equation}
 Dependence on $L^+_{v,g,k}$, $q_{v,g,k}$, and the PPFD derived $R_{v,g,k}$ makes the model nonlinear and recursive. The fitted sign of $\theta_{q,v}$ determines whether sustained recent effective light increases or decreases marginal projected canopy area gain after instantaneous saturation, plant age, canopy size, and replicate have been accounted for.

Dry and fresh mass are terminal outputs. At terminal day $K$, they are predicted as
\begin{equation}
\label{eq:dry_mass_output}
\begin{aligned}
\hat{M}^{\mathrm{dry}}_{v,g,K}
&=\exp\!\left[
\theta_{D,v,0}
+\theta_{D,v,L}\log\!\left(\frac{L_{v,g,K}}{100~\mathrm{cm}^2}\right)
+\theta_{D,v,r}\mathbb{I}(r_g=2)
\right],\\
\hat{M}^{\mathrm{fresh}}_{v,g,K}
&=\exp\!\left[
\theta_{F,v,0}
+\theta_{F,v,L}\log\!\left(\frac{L_{v,g,K}}{100~\mathrm{cm}^2}\right)
+\theta_{F,v,r}\mathbb{I}(r_g=2)
\right].
\end{aligned}
\end{equation}
The $D$ and $F$ parameter sets correspond to dry and fresh mass, respectively. Centering the logarithm at 100 cm$^2$ makes each intercept interpretable as the log mass at a representative terminal canopy size and reduces correlation between the intercept and slope. Each cultivar model was fitted jointly to weighted daily projected canopy area residuals and standardized terminal dry and fresh mass residuals using a robust soft $L_1$ loss with a small $L_2$ parameter penalty. Two independent optimization starts converged to the same objective for each cultivar. Harvest measurements were used as fitting targets and evaluation references for the terminal outputs in Eq.~\eqref{eq:dry_mass_output}, but not to construct the projected canopy area trajectories derived from images in Section~\ref{sec:image_processing} or the daily projected canopy area observation in Eq.~\eqref{eq:target_correction}. Because the growth and harvest output parameters were fitted using the harvest data, agreement with these data shows how well the model fits the data it was trained on. Performance on withheld groups is reported separately.

Two propagation modes were evaluated. Open-loop mode recursively applied Eq.~\eqref{eq:leaf_transition} without a target correction. In observer corrected mode, let $y^L_{v,g,k+1}$ denote the processed daily projected canopy area target and define the asymmetric correction gain together with the corrected state as
\begin{equation}
\label{eq:target_correction}
\begin{aligned}
\ell_{v,g,k+1}
&=
\begin{cases}
0.85, & y^L_{v,g,k+1}\geq L^-_{v,g,k+1},\\
0.35, & y^L_{v,g,k+1}<L^-_{v,g,k+1},
\end{cases}\\
L^+_{v,g,k+1}
&=\max\!\left[
L^+_{v,g,k},
(1-\ell_{v,g,k+1})L^-_{v,g,k+1}
+\ell_{v,g,k+1}y^L_{v,g,k+1}
\right].
\end{aligned}
\end{equation}
The maximum prevents an isolated low target from reducing the estimated projected canopy area below its previously corrected value. The correction is applied only to $L_{v,g,k+1}$, while the recent light state $q_{v,g,k+1}$ remains driven solely by PPFD through Eq.~\eqref{eq:recent_light_state}. The target $y^L_{v,g,k+1}$ is the processed projected canopy area derived from images for day $k+1$ and contains no harvest information, so Eq.~\eqref{eq:target_correction} uses only camera measurements to correct the state. The only departure from a strictly causal filter arises from the nondecreasing trajectory constraint described in Section~\ref{sec:image_processing}. If this constraint is applied sequentially as a running maximum over observed days, the recursion is causal and the resulting errors are sequential filtering errors. If it is instead applied to the complete time series after the crop cycle, the recursion is better viewed as a reconstruction assisted by the target. The results below use this latter, more conservative interpretation.

Model fit was quantified using the coefficient of determination ($R^2$) and root mean squared error (RMSE), with parameters estimated separately for each cultivar. RMSE is the square root of the mean squared difference between model estimates and the corresponding reference values. Daily projected canopy area errors compare estimated and processed group means derived from images in cm$^2$ per plant. Meanwhile, harvest errors compare estimated group mean mass with measured group mean mass, expressed in grams per plant. These units describe errors in the mean value per plant within a group, rather than errors for individual plants.

Leave one trajectory out (LOTO) evaluation withheld the complete growth record for one lighting treatment in one replicate and fitted the model to the remaining 11 trajectories for that cultivar. This procedure was repeated for all 12 trajectories. A trajectory consists of the daily group mean projected canopy areas for a single cultivar, treatment, and replicate. No observation from the withheld trajectory was used for parameter fitting, and all growth and harvest mass parameters were estimated again for each training set. Daily image targets were constructed without using harvest measurements from the withheld group. Projected canopy area RMSE was computed from pooled errors over 294 daily transitions per cultivar, while harvest RMSE was computed from the 12 group mean values per cultivar used during model fitting (Table~\ref{tab:model}). The LOTO observer results use processed images from the withheld trajectory to correct the estimate after each daily model step and therefore evaluate reconstruction with image updates.

Two structural comparisons were used to evaluate the effects of input resolution and the additional light memory state. The first comparison replaced the saturation and induction block over the 288 bins, from Eq.~\eqref{eq:saturating_response} through Eq.~\eqref{eq:daily_effective_response}, with daily DLI and mean PPFD summaries while keeping the remaining projected canopy area and terminal output structure unchanged. The second comparison retained the full PPFD vector and intraday response but removed the recent light state $q_{v,g,k}$ by setting $f_q=1$. Open-loop comparisons were performed without target correction. Observer corrected comparisons instead applied the fixed asymmetric gains in Eq.~\eqref{eq:target_correction} to the processed target, derived from images, of the withheld trajectory.

\section{Results} \label{sec:results}

\subsection{Light input variation used for modeling}
\label{sec:light_input_results}

Table~\ref{tab:ppfd} shows that Replicate 2 received more incident light than Replicate 1 for every treatment, with Always On and Always Off forming the upper and lower extremes. Prediction and Heuristic had nearly identical Replicate 1 cumulative DLI (598.85 and 596.64 mol m$^{-2}$) but different intraday distributions, and Peak 11 shifted the Replicate 1 light centroid about 2 h later than Peak 4:30. DLI therefore described total dose but did not replace the vector used by the model.

\begin{table}
\centering
\caption{Light diagnostics for each treatment and replicate, computed from the 288 sunlight plus LED bins of five minutes each used by the model. The light centroid $\bar{t}_g=\sum_j t_j P_{g,k,j}/\sum_j P_{g,k,j}$, with $t_j$ in hours after 04:30, indicates when daily light was concentrated.}
\label{tab:ppfd}
{\small
\begin{tabular}{@{}llrrrr@{}}
\toprule
Treatment & Rep. & Days & \shortstack{Mean DLI\\(mol m$^{-2}$ d$^{-1}$)} & \shortstack{Cumulative DLI\\(mol m$^{-2}$)} & \shortstack{Centroid\\(h after 04:30)} \\
\midrule
Always On & 1 & 28 & 29.337 & 821.441 & 8.146 \\
Always On & 2 & 27 & 37.597 & 1015.116 & 8.335 \\
Peak 4:30 & 1 & 28 & 20.001 & 560.014 & 8.733 \\
Peak 4:30 & 2 & 27 & 25.612 & 691.534 & 8.874 \\
Prediction & 1 & 28 & 21.388 & 598.853 & 7.548 \\
Prediction & 2 & 27 & 27.566 & 744.279 & 8.311 \\
Peak 11 & 1 & 28 & 21.153 & 592.297 & 10.893 \\
Peak 11 & 2 & 27 & 25.962 & 700.964 & 9.887 \\
Heuristic & 1 & 28 & 21.309 & 596.638 & 7.655 \\
Heuristic & 2 & 27 & 28.448 & 768.096 & 7.956 \\
Always Off & 1 & 28 & 14.287 & 400.033 & 8.351 \\
Always Off & 2 & 27 & 22.547 & 608.758 & 8.598 \\
\bottomrule
\end{tabular}
}
\end{table}

\begin{figure}
\centering
\includegraphics[width=\textwidth]{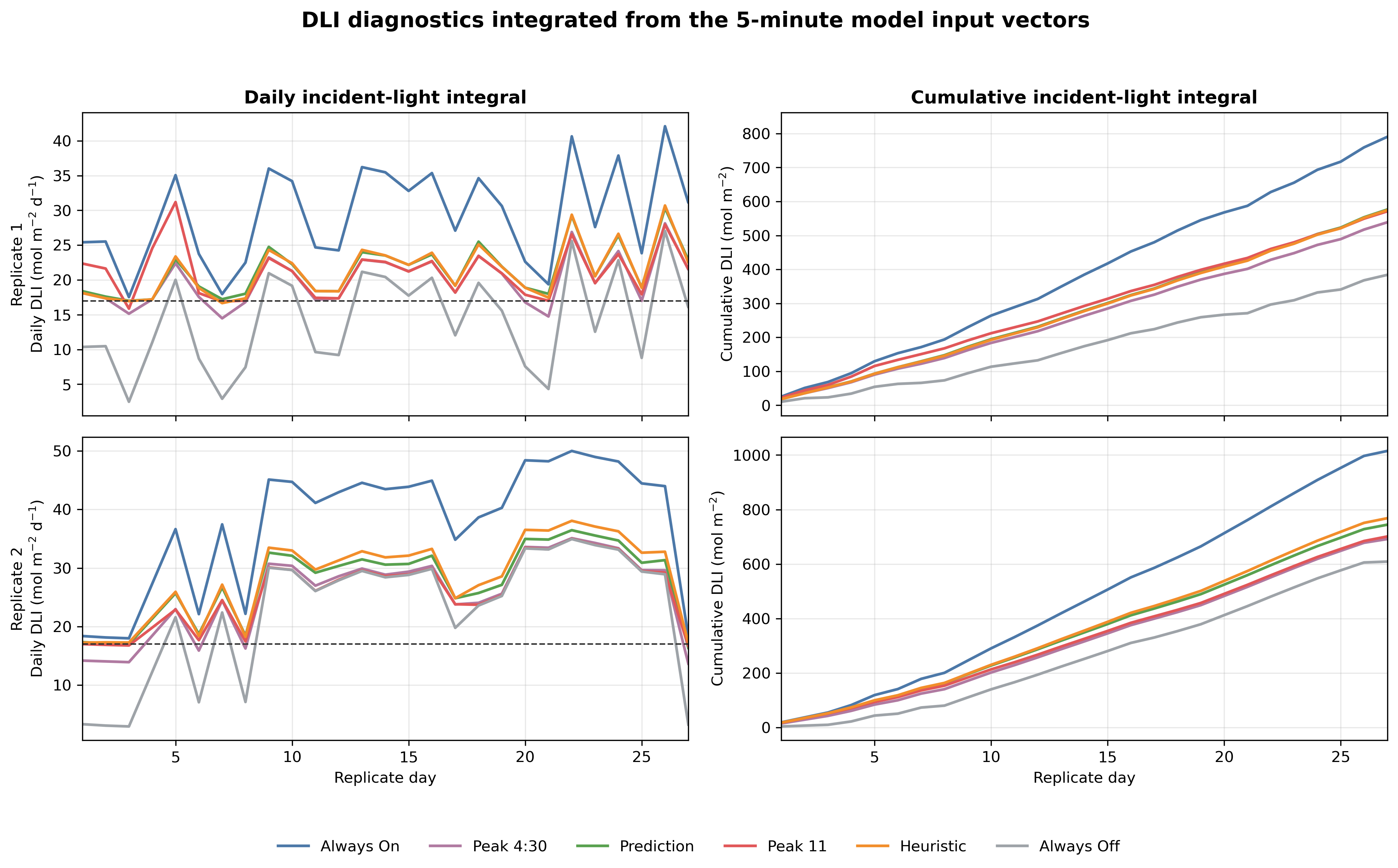}
\caption{Daily (left) and cumulative (right) incident light for Replicate 1 (top) and Replicate 2 (bottom), computed from the sunlight plus LED vectors, sampled every five minutes, supplied to the model. The dashed line marks the 17 mol m$^{-2}$ d$^{-1}$ controller target, which is not an upper limit because sunlight adds to the LED contribution.}
\label{fig:dli}
\end{figure}

\begin{figure}
\centering
\includegraphics[width=\textwidth]{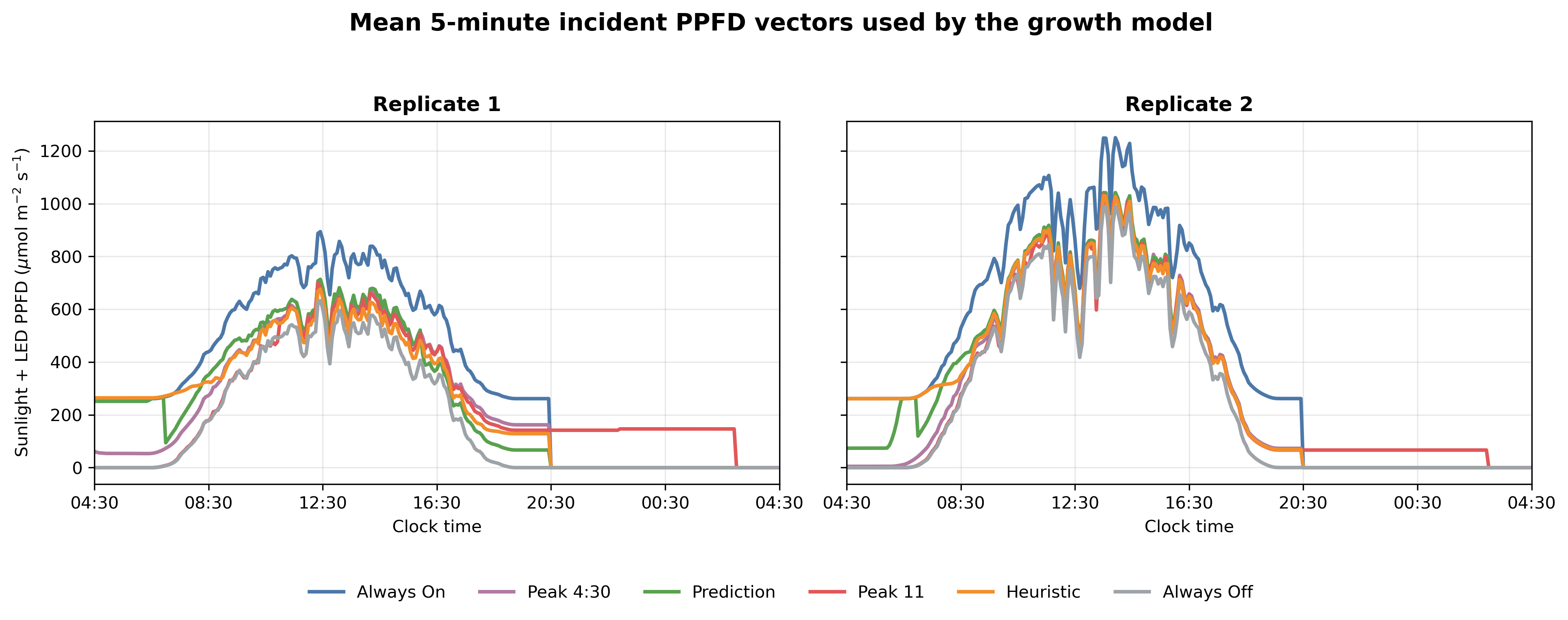}
\caption{Mean sunlight plus LED PPFD profiles, sampled every five minutes, by treatment and replicate, aligned to 04:30.}
\label{fig:ppfd_distribution}
\end{figure}

Figure~\ref{fig:dli} shows daily and cumulative light delivery, and Figure~\ref{fig:ppfd_distribution} shows the mean intraday PPFD profiles. Prediction and Heuristic differed mainly in the timing of LED delivery relative to sunlight, while Peak 11 maintained supplemental light later in the day than Peak 4:30. These timing differences are not captured by DLI.

\subsection{Growth and harvest outcomes derived from images}
\label{sec:growth_harvest_results}

Table~\ref{tab:growth} shows that Always On produced the largest final projected canopy area and harvest mass and Always Off the smallest, with the adaptive treatments in between. Prediction and Heuristic were similar, and their small difference is not interpreted as a ranking given only two temporal replicates. Final projected canopy area can exceed the 81.1 cm$^2$ pot reference because mature leaves extended beyond the rim.

\begin{table}
\centering
\caption{Light dose and terminal outcomes for Hydrolique and Rabello pooled across replicates (mean $\pm$ SD). Cumulative DLI is the mean of the replicate totals in Table~\ref{tab:ppfd}. Projected canopy area was derived from images, and dry and fresh mass are destructive harvest measurements.}
\label{tab:growth}

\resizebox{\textwidth}{!}{%
\begin{tabular}{@{}lrrrr@{}}
\toprule
Treatment & Cumulative DLI (mol m$^{-2}$) & Projected canopy area (cm$^2$ per plant) & Dry mass (g per plant) & Fresh mass (g per plant) \\
\midrule
Always On & 918.279 & $134.8\pm8.0$ & $2.563\pm0.335$ & $57.6\pm7.9$ \\
Peak 4:30 & 625.774 & $107.9\pm20.2$ & $1.725\pm0.561$ & $35.5\pm12.7$ \\
Prediction & 671.566 & $118.0\pm21.1$ & $1.964\pm0.641$ & $46.6\pm14.8$ \\
Peak 11 & 646.630 & $107.2\pm15.6$ & $1.643\pm0.456$ & $37.2\pm8.7$ \\
Heuristic & 682.367 & $117.7\pm26.4$ & $2.012\pm0.818$ & $45.5\pm20.2$ \\
Always Off & 504.395 & $82.9\pm21.6$ & $0.965\pm0.623$ & $21.9\pm14.7$ \\
\bottomrule
\end{tabular}
}
\end{table}

\begin{figure}
\centering
\includegraphics[width=\textwidth]{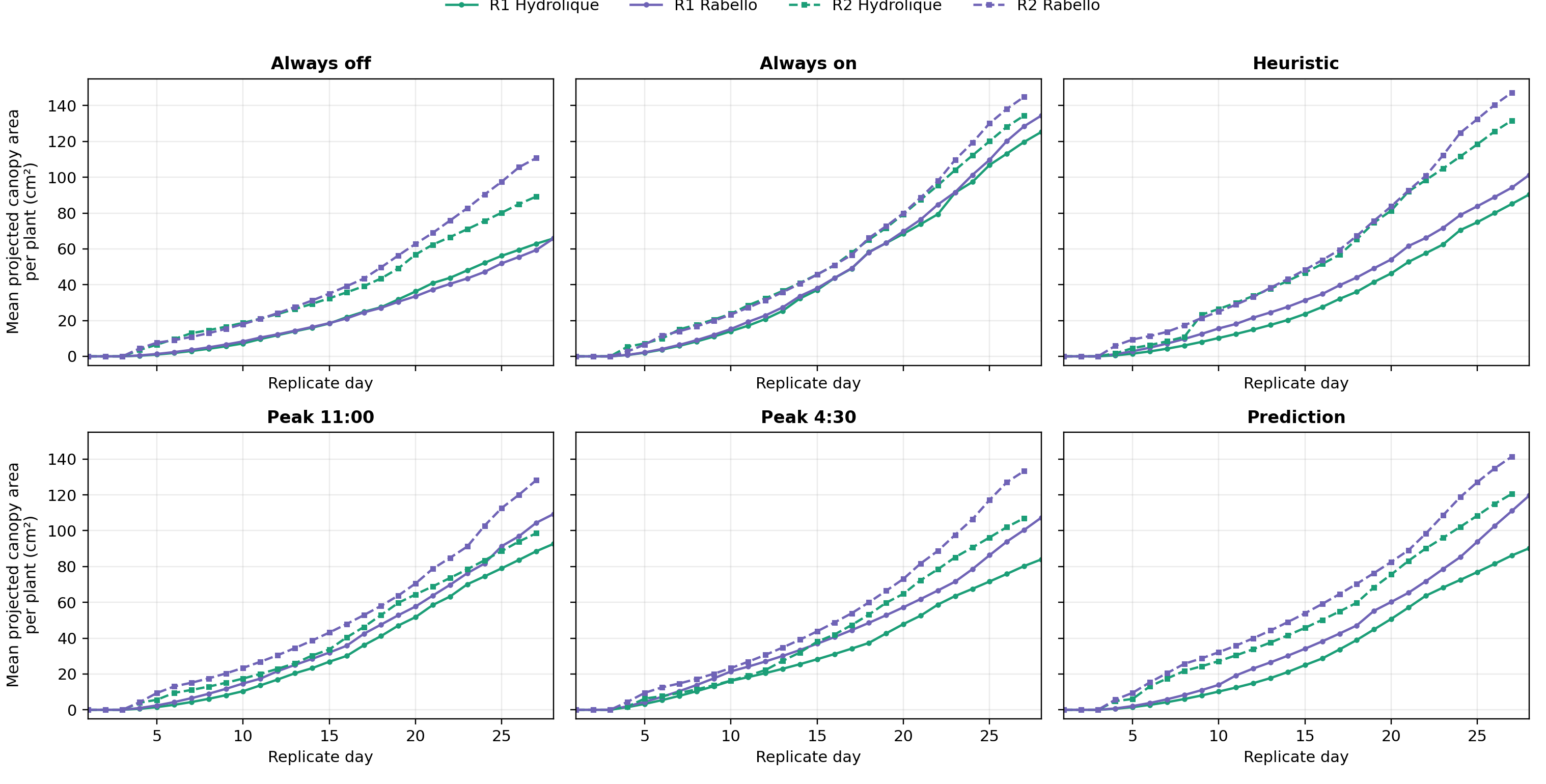}

\caption{Mean projected canopy area per plant, derived from images, for Hydrolique and Rabello in each replicate, with one panel per lighting schedule.}
\label{fig:growth}
\end{figure}

Figure~\ref{fig:growth} shows that treatment differences were small during emergence, when limited canopy cover restricted photon interception, and widened as the canopy developed. 

The image workflow was used directly to create the growth trajectories. Persistent pot identities, physical scaling from the pot rim reference, and retained raw masks helped distinguish image processing failures from biological changes. The nondecreasing constraint provided a stable daily projected canopy area trajectory, but it may suppress temporary decreases associated with changes in leaf angle, occlusion, or stress. The reported trajectories should therefore be interpreted as constrained state estimates rather than raw segmentation measurements. Future studies should retain both constrained and unconstrained estimates and compare them with independent manual masks.

Fresh mass followed the same broad ordering as dry mass, although Prediction slightly exceeded Heuristic. Across all groups, Rabello averaged 2.104 g per plant dry mass and 45.727 g per plant fresh mass, compared with 1.520 and 35.694 g per plant for Hydrolique. Prediction produced 76.6\% of Always On dry mass with 73.1\% of its cumulative DLI, and Heuristic produced 78.5\% with 74.3\%. 

\begin{figure}
\centering
\includegraphics[width=\textwidth]{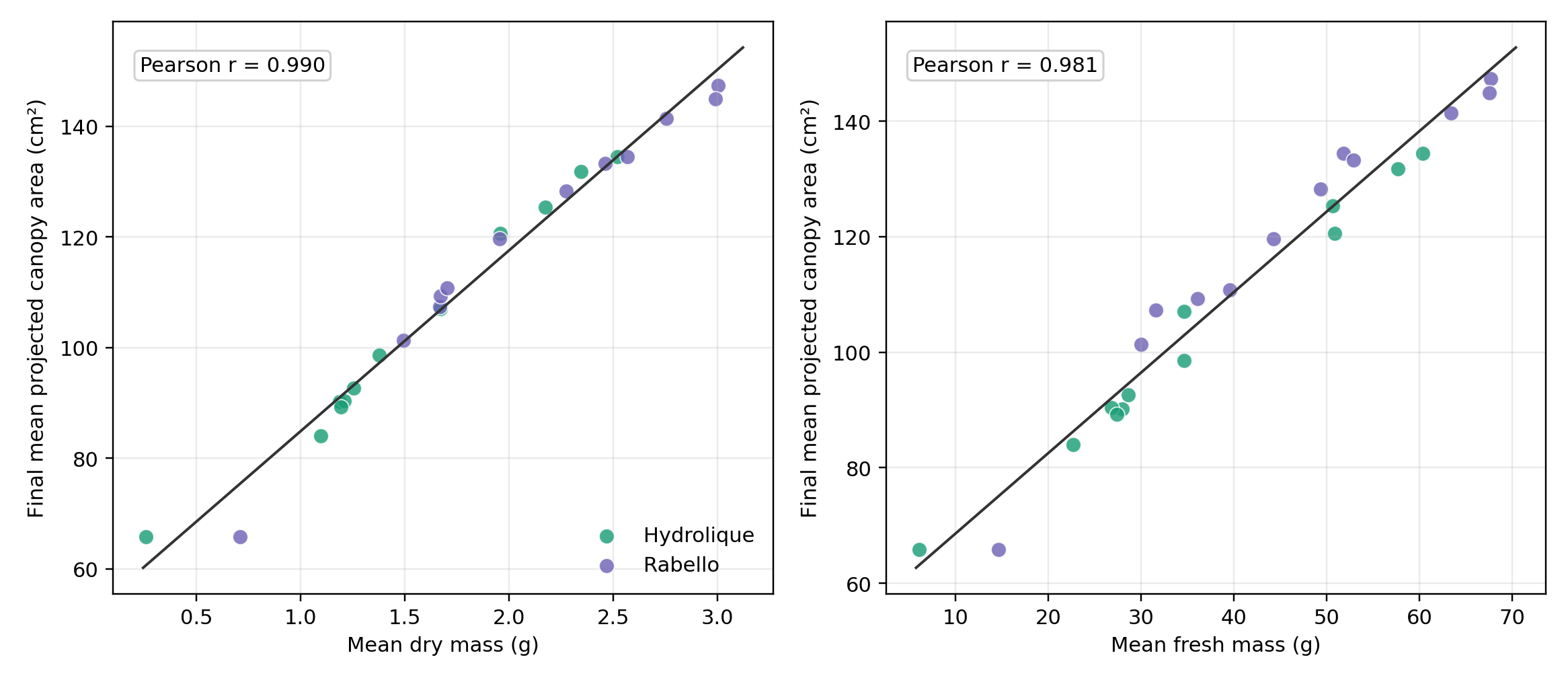}
\caption{Final mean projected canopy area, derived from images, versus measured mean dry mass (left) and fresh mass (right) at harvest. Each point is one cultivar, treatment, and replicate group, and solid lines show linear trends ($r=0.990$ and $r=0.981$, respectively).}
\label{fig:leaf_biomass}
\end{figure}

Figure~\ref{fig:leaf_biomass} shows that groups with larger final projected canopy area had greater harvest mass. Because biomass was measured only at harvest, this association does not show whether the model reproduced the timing or rate of biomass accumulation; daily performance is evaluated against camera estimates in Section~\ref{sec:model_performance_results}.

\begin{figure}
\centering
\includegraphics[width=\textwidth]{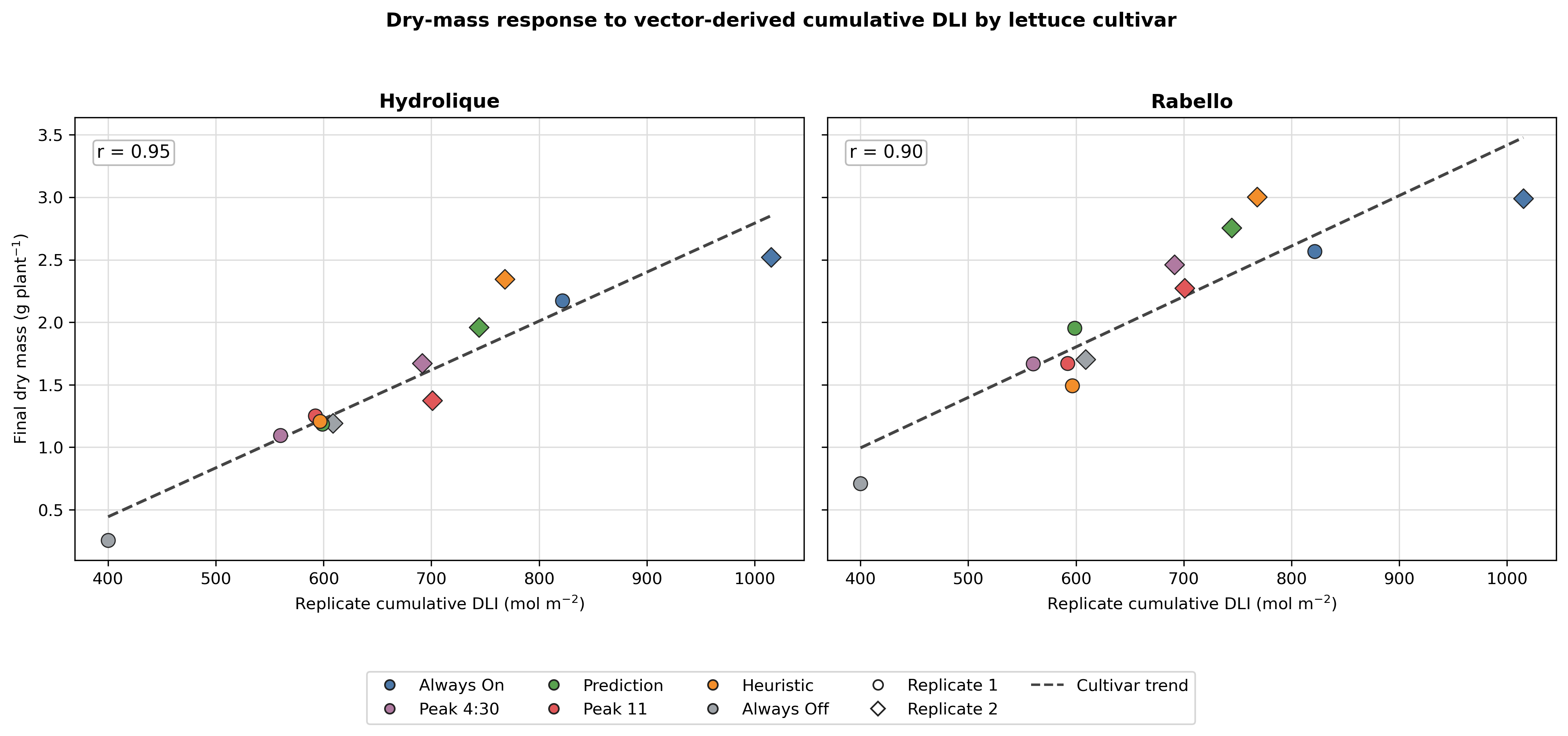}

\caption{Final dry mass versus cumulative DLI for each cultivar. Each point is one treatment and replicate group. Color identifies the schedule, symbol the replicate, and the dashed line the linear trend for each cultivar ($r=0.95$ for Hydrolique and $r=0.90$ for Rabello).}
\label{fig:dry_dli}
\end{figure}

Figure~\ref{fig:dry_dli} shows the relationship between cumulative DLI and dry mass. Dry mass generally increased with cumulative DLI for both cultivars modeled from images, but the observations did not follow a single dose response line. The remaining variation may reflect differences in PPFD timing, sunlight and LED overlap, cultivar, replicate conditions, and greenhouse position.

\subsection{Model accuracy} \label{sec:model_performance_results}

Table~\ref{tab:model} summarizes model performance. Observer RMSE was lower than open-loop RMSE because the processed image corrected projected canopy area after each daily transition driven by PPFD, so observer results describe sequence reconstruction rather than forecasting.
\begin{table}
\centering
\caption{Performance of the separately fitted Hydrolique and Rabello models. Rows labeled in sample use all 12 trajectories. LOTO rows withhold the trajectory of one replicate and treatment per fold and estimate all parameters again. Open loop propagates Eq.~\eqref{eq:leaf_transition} from PPFD only (forecasting), whereas the observer applies the correction of Eq.~\eqref{eq:target_correction} using images (reconstruction), so the difference between the two modes quantifies the added value of daily image updates.}
\label{tab:model}
\resizebox{\textwidth}{!}{%
\begin{tabular}{@{}lllrrrr@{}}
\toprule
Cultivar & Mode & Target & $n$ & $R^2$ & RMSE & Unit \\
\midrule
Hydrolique & Open loop, in sample & Daily projected canopy area & 294 & 0.980 & 4.68 & cm$^2$ per plant \\
Hydrolique & Open loop, in sample & Terminal dry mass & 12 & 0.894 & 0.20 & g per plant \\
Hydrolique & Open loop, in sample & Terminal fresh mass & 12 & 0.876 & 5.44 & g per plant \\
Hydrolique & Observer, in sample & Daily projected canopy area & 294 & 0.999 & 1.21 & cm$^2$ per plant \\
Hydrolique & Open loop, LOTO & Daily projected canopy area & 294 & 0.943 & 7.84 & cm$^2$ per plant \\
Hydrolique & Observer, LOTO & Daily projected canopy area & 294 & 0.998 & 1.39 & cm$^2$ per plant \\
Rabello & Open loop, in sample & Daily projected canopy area & 294 & 0.985 & 4.74 & cm$^2$ per plant \\
Rabello & Open loop, in sample & Terminal dry mass & 12 & 0.879 & 0.23 & g per plant \\
Rabello & Open loop, in sample & Terminal fresh mass & 12 & 0.897 & 5.01 & g per plant \\
Rabello & Observer, in sample & Daily projected canopy area & 294 & 0.999 & 1.06 & cm$^2$ per plant \\
Rabello & Open loop, LOTO & Daily projected canopy area & 294 & 0.961 & 7.53 & cm$^2$ per plant \\
Rabello & Observer, LOTO & Daily projected canopy area & 294 & 0.999 & 1.28 & cm$^2$ per plant \\
\bottomrule
\end{tabular}
}
\end{table}

The full vector input improved the more demanding open loop evaluation on withheld trajectories. Relative to an otherwise identical daily summary input baseline, Hydrolique RMSE on withheld trajectories decreased from 8.64 to 7.84 cm$^2$ per plant (9.2\%), and Rabello decreased from 9.79 to 7.53 cm$^2$ per plant (23.1\%). Percent changes were calculated from the unrounded RMSE values. This comparison evaluates how light is represented in the model rather than the effectiveness of the lighting treatments. DLI remains useful for describing total daily light, but different PPFD patterns can produce the same DLI. In the full vector model, additional light has less effect when PPFD is already high, and rapid increases in PPFD are subject to a short induction response. As a result, morning, midday, and evening light delivery can produce different $R_{v,g,k}$ values even when DLI is similar. The lower open-loop LOTO errors, particularly for Rabello, indicate that the intraday PPFD pattern provides information beyond DLI and mean PPFD.

With the correction derived from images, daily RMSE on withheld trajectories was 1.39 cm$^2$ per plant for Hydrolique and 1.28 cm$^2$ per plant for Rabello. For Hydrolique, RMSE increased by only 0.04 cm$^2$ per plant relative to the daily summary baseline. This small difference indicates that reconstruction error was already largely determined by the processed target update. For Rabello, RMSE improved from 1.83 to 1.28 cm$^2$ per plant.

Adding the recent light state reduced Rabello open-loop and observer corrected mode LOTO RMSE by 0.47 and 0.21 cm$^2$ per plant, respectively. For Hydrolique, it increased open-loop LOTO RMSE by 0.13 cm$^2$ per plant and changed observer corrected mode RMSE by less than 0.01 cm$^2$ per plant. These changes were calculated from unrounded estimates. The added state is therefore cultivar dependent rather than universally beneficial.

Selected fitted parameters are reported in Table~\ref{tab:dynamic_parameters}. The smaller PPFD response scale of Rabello (293.42 versus 811.29 $\umol$ m$^{-2}$ s$^{-1}$ for Hydrolique) indicates that its response approached saturation at lower PPFD within this reduced model. Both $\theta_{q,v}$ estimates were negative, with a larger magnitude for Rabello, and the terminal exponents $\theta_{D,v,L}$ and $\theta_{F,v,L}$ were close to 2 for both cultivars. These parameters are model specific and may also reflect unmeasured canopy and environmental effects, so they should not be interpreted as leaf gas exchange constants.

\begin{table}
\centering
\caption{Selected fitted parameters of the models with two states, fitted separately for each cultivar. Fixed constants ($\tau_i$, $\tau_q$, and the correction gains) are not listed.}
\label{tab:dynamic_parameters}
\begin{tabular}{@{}lrr@{}}
\toprule
Parameter & Hydrolique & Rabello \\
\midrule
$L_{v,0}$ (cm$^2$ per plant) & 1.764 & 0.083 \\
$G_{v,0}$ (cm$^2$ per plant d$^{-1}$) & 14.688 & 9.743 \\
$\theta_{G,v,r}$ & 0.058 & 0.188 \\
$\theta_{G,v,a}$ & 0.204 & $-0.021$ \\
$\theta_{G,v,L}$ & $-0.695$ & $-0.217$ \\
$\theta_{q,v}$ & $-0.405$ & $-0.759$ \\
$P_{s,v}$ ($\umol$ m$^{-2}$ s$^{-1}$) & 811.290 & 293.418 \\
$\theta_{D,v,L}$ & 1.990 & 1.965 \\
$\theta_{F,v,L}$ & 2.074 & 1.881 \\
\bottomrule
\end{tabular}
\end{table}

The negative $\theta_{q,v}$ means that predicted projected canopy area gain becomes smaller after several days of relatively high effective light, even after the model accounts for current PPFD, plant age, canopy size, and replicate.

\begin{figure}
\centering
\includegraphics[width=\textwidth]{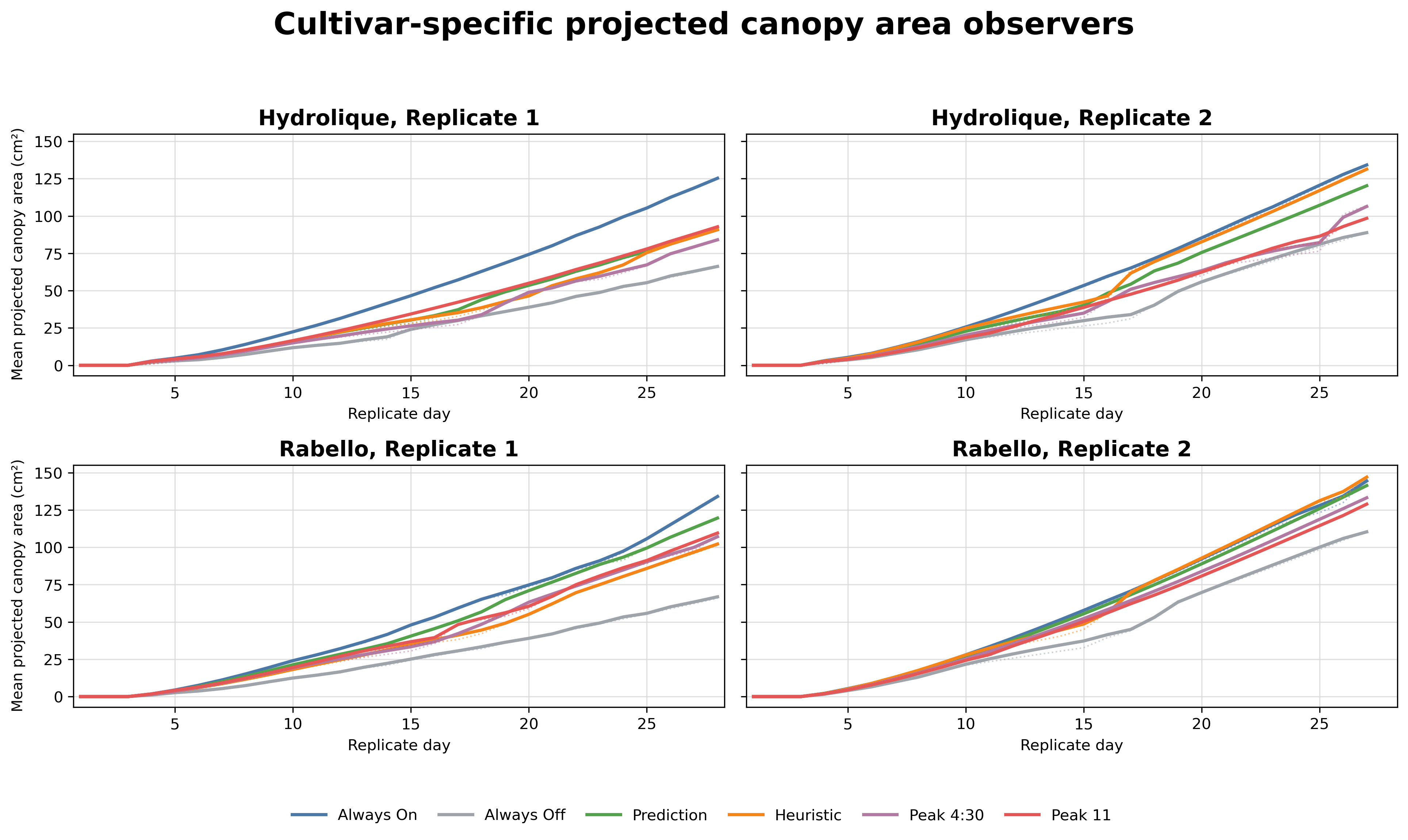}
\caption{Observer trajectories of mean projected canopy area (solid) for each cultivar and replicate, driven by the PPFD vector of 288 bins and corrected toward the daily observations derived from images (dotted) with Eq.~\eqref{eq:target_correction}. Colors distinguish the six lighting schedules.}
\label{fig:cultivar_dynamic_model}
\end{figure}

Figure~\ref{fig:cultivar_dynamic_model} compares the observer trajectories with the daily observations derived from images. Changes in daily slope reflect the measured PPFD vector, the recent light state, and the correction based on images. Whether the observer can also be used for estimation in real time depends on how the nondecreasing constraint is applied, as discussed after Eq.~\eqref{eq:target_correction}.

\begin{figure}
\centering
\includegraphics[width=\textwidth]{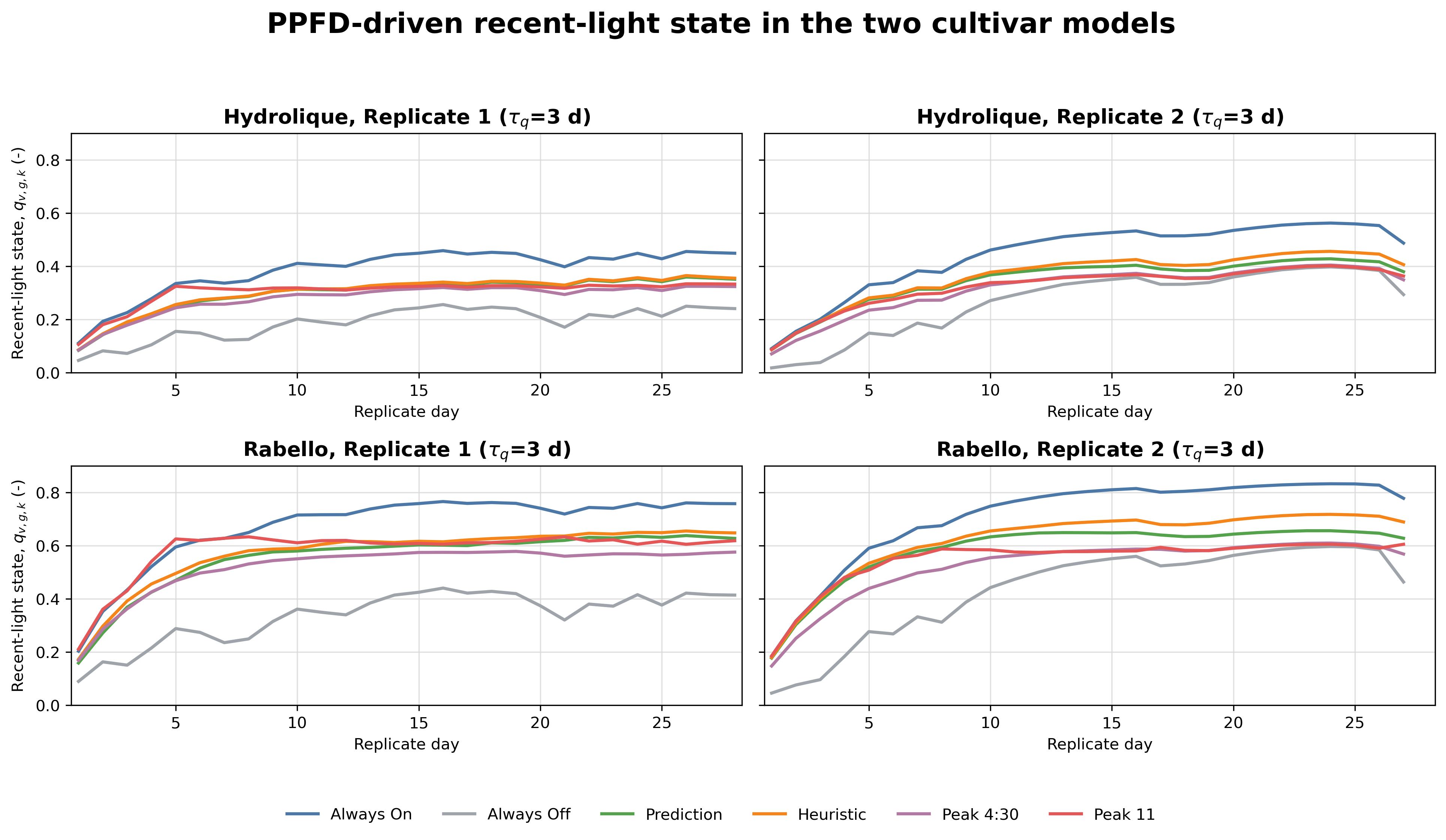}
\caption{Recent light state $q_{v,g,k}$ for both cultivars and replicates, computed with $\tau_q=3$ d in Eq.~\eqref{eq:recent_light_state}. The state is driven only by PPFD and is not corrected by images. Values are indices computed by the model in $[0,1]$ rather than measured photosynthetic capacity.}
\label{fig:recent_light_state}
\end{figure}

Figure~\ref{fig:recent_light_state} shows the recent light state. It increased during canopy establishment and then changed more slowly, with Always On generally highest, Always Off lowest, and the adaptive schedules retaining distinct histories.

For withheld trajectories, the final observer projected canopy area states produced dry mass RMSE of 0.20 and 0.16 g per plant and fresh mass RMSE of 4.90 and 3.53 g per plant for Hydrolique and Rabello, respectively. 

\section{Conclusions}
\label{sec:conclusions}

In this work, we combined greenhouse images, complete PPFD trajectories, and harvest biomass to model plant growth. The results showed that incorporating the full PPFD trajectory improved open-loop prediction of withheld growth trajectories compared with using only daily light summaries (DLI and mean PPFD). Sequential correction using observations derived from images further improved agreement with the observed projected canopy area trajectories. Because biomass was measured only at harvest, this study does not establish the accuracy of biomass estimates during cultivation or independently validate the complete growth trajectory using biomass measurements. Therefore, the reconstructed trajectories should primarily be interpreted as estimates supported by the available image and light measurements rather than as direct measurements of plant growth throughout cultivation. 

With prospective validation, the proposed state-space formulation could support greenhouse lighting control by incorporating predicted plant growth into lighting decisions. Predicted plant states could be evaluated under candidate sunlight and LED profiles to select lighting strategies subject to DLI, electricity, and actuator constraints. Image observations could then be used to periodically correct the estimated plant state, while the component driven by light continues to evolve from PPFD measurements. Future works focus on prospective experiments designed specifically to evaluate prediction and control performance. In particular, lighting profiles with similar DLI but different temporal distributions should be tested, PPFD should be measured independently in each growing zone, and prospective prediction should be evaluated separately from reconstruction assisted by images.

\section*{Data availability statement}

The data that support the findings of this study are available from the corresponding author upon request.

\bibliographystyle{elsarticle-num}
\bibliography{references}

\end{document}